\documentclass[fleqn,a4paper,12pt]{article}
\usepackage{amssymb}
\usepackage{amsmath}
\usepackage[dvips]{graphicx}
\usepackage{epsfig}

\newcommand{\bab}{\end{gather}}
\newcommand{\ri}{{\mathrm i}}
\newcommand{\p}{\partial}
\newcommand{\bea}{\begin{array}}
\newcommand{\eea}{\end{array}}
\newcommand{\beg}{\begin{gather}}

\catcode`@=11 \long
\def\@caption#1[#2]#3{\par\addcontentsline{\csname
ext@#1\endcsname}{#1} {\protect\numberline{\csname
the#1\endcsname}{\ignorespaces #2}} \begingroup \small
\@parboxrestore \@makecaption{\csname fnum@#1\endcsname}
{\ignorespaces #3}\par \endgroup} \catcode`@=12

\newcommand{\la}{\label}

\catcode`@=11 \long
\def\@caption#1[#2]#3{\par\addcontentsline{\csname
ext@#1\endcsname}{#1} {\protect\numberline{\csname
the#1\endcsname}{\ignorespaces #2}} \begingroup \small
\@parboxrestore \@makecaption{\csname fnum@#1\endcsname}
{\ignorespaces #3}\par \endgroup} \catcode`@=12

\begin{document}

\allowdisplaybreaks
 \begin{titlepage} \vskip 2cm

\begin{center} {\Large\bf Revision of the Trembly-TurbinerWinternitz integrals of motion}

 \vskip 3cm {\bf {A. G. Nikitin }\footnote{E-mail:
{\tt nikitin@imath.kiev.ua} }
\vskip 5pt {\sl Institute of Mathematics, National Academy of
Sciences of Ukraine,\\ 3 Tereshchenkivs'ka Street, Kyiv-4, Ukraine,
01024\\}}\end{center}
\vskip .5cm \rm
\begin{abstract} { The corrected and verifiable  form of the TTW integrals of motion is presented}
\end{abstract}
\end{titlepage}
\section{Introduction\label{int}}Symmetries play the key role in theoretical physics and especially in quantum mechanics. The study of symmetries in quantum mechanics is a very  extended research field which  was developed by a number of outstanding scientists.

  Ones of the fundamental papers in this field had been published as long as sixty years ago by Yakov Smorodinsky and  his collaborators \cite{wint1, BM}. They presented the complete classification of superintegrable 2d Schr\"odinger equation admitting second order in momenta integrals of motion. Notice that the generalisation of these results to the 3d case appears twenty years latter in papers  \cite{ev1} and \cite{ev2}.

 Papers \cite{wint1, BM} were very  seminal indeed and gave rice to numerous publications of the followers, see, e.g. survey \cite{wint01}. In particular, integrable and superintegrable system with matrix potentials have been classified for both spin-orbit \cite{w6, w7,w8} and Pauli type interactions \cite{N1, N2, N5}, refer to\cite{Qu,Yu} for the modern trens in this field. Integrable and superintegrable systems with position dependent mass were studied in \cite{N6, N7}

 One of the modern trends is the search for the higher order integrals of motion \cite{Mar, Tur, Mar1, Mar2}, see also  \cite{AGN1} for  the determining equations for such integrals. Notice that in fact higher order symmetries have  very old roots, and the third order integrals of motion were classified before the second order ones \cite{n3:1}. However the completed classification of the systems admitted such integrals appears a bit latter \cite{Tsi, n3:3, n3:4}.

One of the most famous papers devoted to the higher order integrals of motion has been published  in 2009 \cite{Tur} where the infinite family of the 2d Schr\"odinger equations admitting polynomial  integrals was discovered. This paper has the great impact, and  the  number of its citations continues to increase  very rapidly.

One of the reasons of the mentioned paper impact is that it presents the explicit form of the Hamiltonians admitting the four, six and eighth  order integrals of motion together the explicit form of these integrals. At the best of my knowledge this is the recording result including the highest known order of the integral.

  But nothing is perfect in this world, and  I take a courage to fix certain  points of this outstanding paper which can (and have to) be modernized.

First  the authors did not show the way used to obtain such complicated integrals of motion, so we have no chance to study and use the  tools exploited  to obtain such great results. Moreover, in the paper we cannot find any proof that the final results are correct. In addition these results are presented in a very cumbersome form, the presentation of explicit expressions for the integrals of motion   requested around ten journal pages! And it is hard to believe that at least one of the numerous readers of the  paper had verified these  results.

We decide to make this hard job and provide such verification. A specific reason to do it is that
  the generic determining equations for {\it arbitrary order} integrals admitted by Schr\"dinger equations in the space of {\it arbitrary dimension} deduced in \cite{AGN1} where never used in practices, and it is interesting  to verify their effectiveness using a some nice and well studied system. Surely, the perfect subject for such test was the TTW system presented in \cite{Tur}.

To my great astonishment, this test gives absolutely unpredictable
 result: at least one of the integrals of motion presented in \cite{Tur} does not commute with the related Hamiltonian!

 This circumstance gives rise to the present research where we find the correct form of the higher order integrals of motion admitted by the TTW system. Moreover, we present a clear proof that the corrected integrals do commute with the  TTW Hamiltonians.

 We show that the TTW systems do admit the higher order integrals of motion. However,
 the correct form of these integrals differs from the one presented in \cite{Tur}.

\section{The second order integral of motion \la{sect1}}

Let us start with the generic 2d Hamiltonian
\begin{gather}\la{e1}H=P_1^2+P_2^2+V.\end{gather}
where $P_a=-\ri \frac{\p}{\p_a}, V=V(x_1,x_2), a=1, 2.$

The second order integrals of motion which can be admitted  by Hamiltonian (\ref{e1}) had been classified long time ago by Yakov Smorodinsky and his collaborators, refer to classical papers  \cite{wint1,BM}. Notice that the analysis presented in these and numerous the following papers was restricted to maximally superintegrable systems, i.e., the systems admitting a pairs o f such integrals. The systems which are integrable but not superintegrable were found in the very recent paper \cite{NNN}.

Hamiltonian (\ref{e1}) commutes with the following second order differential operator
\begin{gather}\la{q1} \hat L=L_3^2+G(\varphi)\end{gather}
where $L_3=x_1P_2-x_2P_1, \varphi=\arctan\left(\frac{x_2}{x_1}\right)$, provided the potential $V$ has   the following form:
\begin{gather}\la{Pot1}
V=V^{(0)}+U\end{gather}
where the first and the second terms satisfy the equations
\begin{gather}\la{de01}x_1V^{(0)}_2-x_2V^{(0)}_1=0\end{gather}
and
\begin{gather}\la{de02}x_1U_1+x_2 U_2+2U=0\end{gather}
correspondingly, were we denote $U_a=\frac{\p U}{\p x_a},  \ (V_0)_a=\frac{\p V_0}{\p x_a}, a=1,2.$

Equations (\ref{de01}) and  (\ref{de02}) are solved by the following functions:
\begin{gather}\la{dde}V_0=F(r^2),    \ U=\frac{G(\varphi)}{r^2}\end{gather}
were $r^2=x_1^2+x_2^2, \  \varphi=\arctan\left(\frac{x_2}{x_1}\right).$
In the particular case
\begin{gather}\la{U1}V_0=\omega r^2, \ U=V^{(1)}+V^{(2)}=\frac{\mu}{x_1^2}+ \frac{\nu}{x_2^2} \end{gather} formula (\ref{Pot1}) represents the Smorodinsky-Winternitz potential, and the related integral of motion (\ref{q1}) looks as follows:
\begin{gather}\la{q01}\hat L=\hat L_{(1)}=L_3^2+\frac{\mu}{\sin(\varphi)^2}+ \frac{\nu}{\cos(\varphi)^2}.\end{gather}

The Smorodinsky-Wintenitz Hamiltonian  admits one more integral of motion which has the following form:
\begin{gather}\la{q2}Q^{(1)}=P_1^2-P_2^2+\omega (x_1^2-x_2^2)+\frac{\mu}{x_1^2}-\frac{\nu}{x_2^2}\end{gather}

Notice that operator (\ref{q2}) can be represented in the following form:
\begin{gather}\la{qq2}Q_{(1)}=\tilde Q+F(x_1,x_2)\end{gather}
where
\begin{gather}\la{qqq2}\tilde Q=P_1^2-P_2^2+\cos(2\varphi)(V_0+V_1-V_2)\end{gather}
and $F(x_2,x_2)=\sin(\varphi)^2(V_1-V_2).$

\section{Generic TTW system}

The Schr\"odinger equation with the Smorodinsky-Winternitz potential  is a particular case of the generic TTW systems which include the following generalizations of potential  (\ref{U1})
\begin{gather}\la{Pot2}V=\omega r^2+\frac{\mu k^2}{r^2\sin(k\varphi)^2}+ \frac{\nu k^2}{r^2\cos(k\varphi)^2}\end{gather}
where
$k$ is integer, $k$ and $\omega>0$, and $\mu, \nu>\frac{1}{4k}.$

The importance of the TTW systems is caused by the numerous reasons. In particular they have interesting physical applications: for k = 2 we have   BC2 rational model \cite{Ol},  for k = 3 such system  is related to the Wolfes model \cite{TT1},
 if $\omega = 0$ it reduces to the A2/3-body rational Calogero
model \cite{Cal}, and so on. But the main reason of the interest of numerous researchers in these systems is caused by their rather nontrivial symmetries.

Whenever $k\neq 1$ the related Hamiltonian (\ref{e1}) does not admit integral of motion (\ref{q2}). However, as it was declared in \cite{Tur}, it admits another integral of motion of order $2k$.  Moreover, in the mentioned paper the explicit expressions for this additional integral for $k=2, 3, 4$ presented. The direct verification of these results is one   of the goals of the present paper.

It is evident that for $k$ integer Hamiltonian (\ref{e1})
is invariant with respect to dihedral $I_{2k}$ group of rotations. Let is mention also a bit less  evident discrete symmetry of this Hamiltonian. Namely, for $k$ even it is invariant with respect to the following change of the independent variables:
\begin{gather}\la{DT} x_1\to x_2,   \ x_2 \to x_1\end{gather}
which is a superposition of the rotation and reflection. If $k$ is odd then to keep the form of the Hamiltonian  transformations (\ref{DT}) should be added by the following change of the coupling constants:
\begin{gather} \la {DT1}\mu \to \nu, \ \nu \to \mu.\end{gather}

The mentioned symmetry generates the certain restrictions on the form of the integrals of motion which we will use as a preliminary test of the correctness of these forms.

\section {Integrals of motion admitted by the TTW system with $k=2$}

Consider the TTW system for $k=2$. The related potential (\ref{Pot2}) being written in Cartesian coordinates is
reduced to the  form presented in (\ref{Pot1})
where
\begin{gather}\la{W12}V^{(0)}=\omega r^2, \ \ U=V^{(1)}+V^{(2)}, \ \ V^{(1)}=\frac{4\nu (x_1^2+x_2^2)}{(x_1^2-x_2^2)^2},\ \  V^{(2)}=\frac{\mu (x_1^2+x_2^2)}{x_1^2 x_2^2}.\end{gather}

Let us note that the last term in (\ref{W12}) is nothing but a particular case of the Smorodinsky-Winternitz potential, so for the case of trivial parameter $\mu$ the considered Schr\"odinger equation still admits two  second  integrals of motion, i.e., (\ref{q1}) and (\ref{q2}).
 However, if  $\mu\neq0$ the related Hamiltonian does not commute with (\ref{q2}).

Notice that integral (\ref{q1}) is reduced to the following form:
\begin{gather}\la{q} \hat L=\hat L^{(2)}=L_3^2 +\frac{4\nu }{\cos(2\varphi)^2}+\frac{4\mu}{\sin(2\varphi)^2}.\end{gather}

Nevertheless the considered system is superintegrable  since it admits the fourth order integral of motion of the following form\cite{Tur} :
\begin{gather}\la{TTW}\begin{split}&Q^{(2)}=(P_1^2-P_2^2-\omega^2(x_1^2-x_2^2))^2+
\mu\left\{\frac{(x_1^2-x_2^2)}{x_1^2x_2^2},(P_1^2-P_2^2)\right\}\\&
-4\nu\left\{\frac{(x_1^2+x_2^2)}{(x_1^2-x_2^2)^2},(P_1^2+P_2^2)\right\}-
16\nu\left\{\frac{x_1x_2}{(x_1^2-x_2^2)^2},P_1P_2\right\}\\&
-\frac{2\mu\omega^2(x_1^4+x_2^4)}{x_1^2x_2^2}+
\frac{16\nu^2}{(x_1^2-x_2^2)^2}+
\frac{\mu^2(x_1^2-x_2^2)^2}{x_1^4x_2^4}+\frac{8\mu\nu}{x_1^2x_2^2}
.
\end{split}\end{gather}

First let us note that operator (\ref{TTW}) like Hamiltonian (\ref{e1}) including potential (\ref{W12}) is invariant with respect to reflection (\ref{DT}).
It  looks rather cumbersome, and it is not a surprising property for the fourth order integral of motion. Nevertheless its presentation can be essentially simplified provided we will use a linear combination of operator (\ref{TTW}) and squared Hamiltonian instead of $Q$. Indeed, choosing such combination in the following form
\begin{gather}\la{q7}\tilde Q^{(2)}=\frac14(H^2-Q^{(2)}), \ Q^{(2)}=H^2-4\tilde Q_{(2)}\end{gather}
we come to a rather elegant presentation of the considered symmetry, namely:
\begin{gather}\la{q8}\tilde Q_{(2)}=\left(P_1P_2+\frac{x_1x_2}{r^2}(V^{(0)}-V^{(1)})\right)^2+
\mu\left(\frac{P_1^2}{x_2^2}+\frac{P_2^2}{x_1^2}\right)
+\frac{x_1^2x_2^2}{r^4}V^{(1)}(V^{(1)}+2V^{(2)}) \end{gather}
which is in accordance  with (\ref{TTW}) up to the constant term.

Thus we  optimize the presentation of the fourth order integral of motion proposed in
 \cite{Tur} and show that it can be reduced  to  form (\ref{q8}). This form is convenient for the evolution of its  commutator with the Hamiltonian.

 Notice that integral of motion (\ref{TTW}) can be rewritten also in the following nice form:
\begin{gather}\la{Q4} Y_4=\tilde H^2-\frac2{r^2}\{\hat L,V_1\}+F\end{gather}
where $\tilde H$ has the form presented in (\ref{qqq2}) but includes potentials (\ref{W12}),
and
\begin{gather}\la{q00}F=4\cos(2\varphi)^2V_1(V_2-V_0)-2\sin(2\varphi)^2V_0V_2\end{gather}

In other words the considered integral of motion in fact has a rather simple structure, being   a sum of  squared operator (\ref{qqq2}), integral of motion (\ref{q}) multiplied by  $V_1$ and  function (\ref{q00}).
As it will be shown in the following, this observation opens the way for effective construction of the higher order integrals of motion.

\section{Superintegrable systems admitting generalised integrals of motion   (\ref{q8})}

Let us search for integrals of motion of the following special but rather generic form:
\begin{gather}\la{q12}\begin{split}&\tilde Q^{(2)}=(\mu^{(4,0)}\cdot P_1^2\cdot P_1^2)+(\mu^{(3,1)}\cdot P_1^2\cdot P_1P_2)+(\mu^{(2,2)}\cdot P_1^2\cdot P_2^2) +(\mu^{(1,3)}\cdot P_1P_2\cdot P2^2) \\& +(\mu^{(0,4)}\cdot P_2^2\cdot P_2^2)+\frac12\left( \{\mu^{(2,0)},P_1^2\}+\{\mu^{(1,1)},P_1P_2\}
+\{\mu^{(0,2)},P_2^2\}\right)+\mu^{(0,0)}\end{split}\end{gather}
where $\mu^{(m,n)}$ are functions of $x_1, x_2$, $\{.,.\}$ are anticommutators, and the symbol $(A\cdot B\cdot C)$ denotes the symmetrised product of operators $A, B$ and $C$, i.e.,
\begin{gather}\la{PR}(A\cdot B\cdot C)=\frac16(ABC+ACB+BAC+BCA+CAB+CBA).\end{gather}.

Calculating the commutator of operator  (\ref{q12}) with the generic Hamiltonian (\ref{e1}) and equating to zero the coefficients for the same powers of momenta $P_a^mP_b^n$ we come to the following system of the determining equations for coefficient functions $\mu^{ab}, \mu_0$ and potential $V$:

\begin{gather}
\la{de6}\mu^{(0,4)}_1=\mu^{(4,0)}_2=0, \ 3\mu^{(3,1)}_1+ 2\mu^{(2,2)}_2=0, \ 3\mu^{(1,3)}_2+ 2\mu^{(2,2)}_1=0,\\\la{de7}
\begin{split}&4\mu^{(4,0)}V_1+\mu^{(3,1)}V_2-2\mu^{(2,0)}_1=0,\\
&4\mu^{(0,4)}V_2+\mu^{(1,3)}V_1-2\mu^{(0,2)}_2=0,\\&
3\mu^{(3,1)}V_1+2\mu^{(2,2)}V_2-2\mu^{(2,0)}_2-2\mu^{(1,1)}_1=0,\\&
3\mu^{(1,3)}V_2+2\mu^{(2,2)}V_1-2\mu^{(0,2)}_1-2\mu^{(1,1)}_2=0,\end{split}\\\la{de8}
\begin{split}&V_1-\mu^{(2,0)}_2-\mu^{(1,1)}_1=0,\\&
V_2-\mu^{(0,2)}_1-\mu^{(2,0)}_2=0,\\&2\mu^{(2,0)}V_1+\mu^{(1,1)}V_2-2\mu^{(0,0)}_1=0,
\\&\mu^{(1,1)}V_1+2\mu^{(0,2)}V_2-2\mu^{(0,0)}_2=0\end{split}\end{gather}
where we denote $V_a=\frac{\p V}{\p x_a}, \mu^{(n,m)}_a=\frac{\p \mu^{(n,m)}}{\p x_a}, a=1,2. $

Equations (\ref{de6}) define the fourth order Killing tensor, for its explicit form see, e.g., \cite{N9}.
 For integral (\ref{q8}) we have the only fourth order term corresponding to $\mu^{(2,2)}=1$. In this case operator (\ref{q12}) is reduced to the following form
\begin{gather}\begin{split}\la{q9}&Q_{(2)}=\left\{P_1^2,P_2^2\right\}+\left\{\mu^{(2,0)},P_1^2\right\}
+\left\{\mu^{(1,1)},P_1P_2\right\}+\left\{\mu^{(0,2)},P_2^2\right\}+2\mu^{(0,0)}.\end{split}\end{gather}
 Equations (\ref{de7}), (\ref{de8}) are essentially reduced too and include only six conditions, namely
\begin{gather}\la{dede1}\mu^{(2,0)}_1=0, \ \mu^{(0,2)}_2=0,\end{gather}
and
\begin{gather}\la{dede}\begin{split}&
V_1-\mu^{(0,2)}_1-\mu^{(1,1)}_2=0,\\&V_2-\mu^{(0,2)}_2-\mu^{(1,1)}_1=0,\\&2\mu^{(2,0)}V_1+
\mu^{(1,1)}V_2-2\mu^{(0,0)}_1=0,\\&2\mu^{(0,2)}V_2+
\mu^{(1,1)}V_1-\mu^{(0,0)}_2=0.\end{split}\end{gather}

Let us search for superintegrable systems admitting the second order integral of motion (\ref{q1}) and the fourth order integral of the form presented in (\ref{q9}). The generic form of the related potential is given by equation (\ref{Pot1}).

 We start with the case when the second term in the r.h.s. of (\ref{Pot1})  is trivial and so condition (\ref{de01}) is satisfied. The only solution for the system of equations (\ref{dede}) and (\ref{de01}) for potential $V=V^{(1)}$ is a  linear combination of a constant with the oscillator potential:
\begin{gather}\la{pot2}V=V^{(0)}=\omega r^2.\end{gather}

Consider now the case when the first term in potential (\ref{Pot1}) is trivial.
  Then Hamiltonian (\ref{e1}), (\ref{Pot1}) admits dilatation transformations which does not change its form but generate the same multiple for $P_1^2, P_2^2$ and $V$. To be consistent, the second integral of motion also has to admit this symmetry. It is the case provided all unknowns $\mu^{(2,0)}, \mu^{(0,2)}, \mu^{(1,1)} $ , and $\mu^{(0,0)}$ are homogeneous functions with the homogeneity degree $d=-2$ and $d=-4$ respectively. In other words, we have the following additional conditions
\begin{gather}\la{acon}\begin{split}&x_1U_1+x_2U_2=-2U, \\& x_1\mu^{(a,b)}_1+x_2\mu^{(a,b)}_2=-2\mu^{(a,b)}, \ a^2+b^2\neq0,
 \\&x_1\mu^{(0,0)}_1+x_2\mu^{(0,0)}_2=-4\mu^{(0,0)}\end{split}\end{gather}

The overdetermined system (\ref{dede}), (\ref{acon}) is easily solvable and has three  solutions for the potential:
\begin{gather}\la{Pot01}U=\frac{\mu }{x_1^2}+\frac{\nu}{x_2^2} ,\\\la{Pot7}U=\frac{\mu} {(x_1+x_2)^2}+\frac{\nu} {(x_1-x_2)^2}\\\la{Pot6}
U=\frac{4\nu r^2}{(x_1^2-x_2^2)^2}+\frac{\mu r^2}{x_1^2x_2^2}\end{gather}
where $\mu $ and $\nu $ are arbitrary constants.

Equations (\ref{Pot01}) and (\ref{Pot6}) represent the Smorodinsky-Winternitz and TTW potentials correspondingly. Potential (\ref{Pot7})  is equivalent to (\ref{Pot01}) up to rotations.

Thus the only  potential  which generates the fourth order integral of motion of the form (\ref{q9}) which is not reduced to a square of the second order integrals  is the linear combination of potential (\ref{pot2}) and  (\ref{Pot6}). To specify this fourth order  integral  we solve the system (\ref{dede}), (\ref{acon}) where $V$ is a priory fixed as this combinations. As a result of very simple calculations we obtain the following explicit expressions for functions $\mu^{ab}$ corresponding to potential (\ref{Pot6}):
\begin{gather}\la{sol1}\begin{split}&\mu^{(2,0)}=\frac{\mu}{x_2^2}, \ \mu^{(0,2)}=\frac{\mu}{x_1^2},
 \ \mu^{(1,1)}=\frac{2x_1x_2}{r^2}(V^{(0)}-V^{(1)})\\&
 \mu^{(0,0)}=-2\frac{x_1^2x_2^2}{(x_1^2+x_2^2)^2}(2V^{(0)}V^{(2)}+(V^{(0)}-V^{(1)}-V^{(2)})^2).\end{split}\end{gather}

The related integral of motion (\ref{q9}) is reduced to the  form presented in (\ref{q8}).

Thus we present a simple formal proof that operator (\ref{q8}) do commutes with the $k=2$ TTW Hamiltonian and that potential (\ref {Pot6}) is the only inequivalent one compatible with the  fourth order  integral of motion of generic form (\ref{q9}).

  \section{Six order integral of motion for the $k=3$ TTW system\la{six}}

The next step is the revision of the six order integral of motion admitted by the TTW system with $k=3$ .
The related version of the TTW potential looks as follows:
\begin{gather}\la{pot1}V=\omega^2r^2+U, U=V^{(1)}+V^{(2)}\end{gather}
were
\begin{gather}\la{pot21}V^{(1)}=\frac{\mu r^4}{(x_2^3-3x_1^2x_2)^2}, \ V^{(2)}=\frac{\nu r^4}{(x_1^3-3x_2^2x_1)^2}.\end{gather}

The 2d Hamiltonian commutes with operator (\ref{q1}) which is reduced to the following form:
\begin{gather}\la{qq01}\hat L=\hat L_{(3)}=L_3^2+\frac{\mu r^6}{(x_2^3-3x_1^2x_2)^2} + \frac{\nu r^6}{(x_1^3-3x_2^2x_1)^2}.\end{gather}

There is  one more known integral of motion admitted by the mentioned Hamiltonian, and it is the  six order differential operator found in  \cite{Tur}. However, its explicit form presented in \cite{Tur} is very cumbersome, it requested more than completed journal page. The direct verification of its commutativity with the Hamiltonian needs too hard work and we prefer its direct deduction.

The leading terms in the TTW integral of motion has the following form (refer to Appendix A in \cite{Tur}):
\begin{gather}\la{q11}Y_6=P_1^6-6P_1^4P_2^2+9P_1^2P_2^4+...\end{gather}
were the dots denote the terms whose order in momenta is less than six.

The unpleasant property of equation (\ref{q11}) is that it  includes momenta $P_1$ and $P_2$ in unequal rights in spite of the fact that potential (\ref{pot1}) is invariant with respect to the transformations (\ref{DT})  and (\ref{DT1}). To improve this property we add to (\ref{q11}) the term with obviously commutes with the Hamiltonian $H$, and this term is  $-\frac12H^3$. As a result we come to the form symmetric in $P_1$ and $P_2$:
\begin{gather}\la{pot3}Q_0=P_1^6-P_2^6+15(P_1^2P_2^4-P_2^2P_1^4).\end{gather}

It is convenient to  represent the related integral of motion in the following form:
\begin{gather}\la{QQQ}\begin{split}&Q_{(3)}=4\tilde H^3-3(\tilde H\cdot H\cdot H) +\tilde Q\end{split}\end{gather}
where
\begin{gather}\la{QaQ}\begin{split}&\tilde Q=(F^1\cdot H\cdot H) +(F^2\cdot \tilde H\cdot \tilde H)+(F^3\cdot H\cdot\tilde H)+(F^4\cdot \hat L\cdot H)+(F^5\cdot \hat L\cdot\tilde H)\\&+\frac12(\{F^6,\hat L\}+\{F^7,H\}+\{F^8,\tilde H\})+F^9,\end{split}\end{gather}
$F^1, F^2, ..., F^9$ are functions of $x_1$ and  $x_2$, $H$ is Hamiltonian (\ref{e1}) with potential (\ref{pot1}), $\hat L$ is operator (\ref{qq01}) which by definition commutes with the Hamiltonian,
\begin{gather}\la{h}\tilde H=P_1^2-P_2^2+\tilde V, \ \tilde V=V^{(1)}-V^{(2)}+\omega(x_1^2-x_2^2),\end{gather}
$\{F_6,\hat L\}$ is the anticommutator of $F_6$ with $Q_1$, the symbol $(A\cdot B\cdot C)$ denotes the symmetrised product of operators $A, B$ and $C$, represented in (\ref{PR}).
Indeed,using the identities
\begin{gather}\la{00} A^k=[H, F^k] \equiv -\ri (\{P_1,F^k_1\}+ \{P_2,F^k_2)\}, \ B=[H,\tilde H] \equiv 2\ri (\{P_1, V_1^{(2)}\}-\{P_2, V_2^{(1)}\})\end{gather}
it is very easy to calculate the commutator of operator (\ref{QQQ}) with the Hamiltonian:
\begin{gather}\la{COM}\begin{split}&[H,Q]=12(B\cdot \tilde H\cdot \tilde H )-3(B\cdot  H\cdot  H)+(A^1\cdot H\cdot H) +(A^2\cdot \tilde H\cdot \tilde H)+(A^3\cdot  H\cdot \tilde H)\\&+(A^4\cdot \hat L\cdot H)+(A^5\cdot \hat L\cdot\tilde H)+\{A^6,\hat L\}+\{A^7,H\}+\{A^8,\tilde H\}+\{F^8,B\}\\&+A^9+2(F^2\cdot B\cdot \tilde H)+(F^3\cdot H\cdot B)+(F^5\cdot \hat L\cdot B).\end{split}\end{gather}
By definition expression (\ref{COM}) (which represents the linear combination of the powers of momenta  $P_aP_bP_cP_dP_e$,   $P_aP_bP_cP_d$, $P_aP_bP_c$, $P_aP_b$ and $P_a$ whose coefficients are unknown functions) should be equal to zero. Equating   to zero these coefficients we come to the  determining equations presented in Appendix A, whose solutions have the following form:\begin{gather}\la{solu}\begin{split}&F^1 = 8U\cos(2\varphi)+2(2-\cos(4\varphi))W,\
F^2 = -16U\cos(2\varphi)+8W,\\&
F^3 = \cos(2\varphi)W+4(3-4\cos(4\varphi))U,\
F^4 = -\frac{1}{r^2}(8U\cos(2\varphi)+W),\\&
F^5 = \frac4{r^2}(3\omega r^2-4\cos(2\varphi)W-4U),\\&
F^6 =\frac4{r^2}(2(3W\omega r^2+4U^2-2W^2)\cos(2\varphi) -4U^2\cos(2\varphi)^3+\omega r^2W\sin(2\varphi)^2),\\&
F^7 = 8(U\omega r^2+3U^2)\cos(2\varphi)^3+2(4W^2-7U\omega r^2-16U^2)\cos(2\varphi)-3\omega r^2W),\\&
F^8 = 4(5U^2\cos(2\varphi)^2+4U\omega r^2\sin(2\varphi)^2-6UW\cos(2\varphi)+W^2),\\&
F^9 = -8(U(4\omega r^2+U)\cos(2\varphi)^2-2UW\cos(2\varphi)-4U\omega r^2+W^2)\cos(2\varphi)U\end{split}\end{gather}

Thus we obtain the  explicit form of the six order integral of motion presented in (\ref{QQQ}) and (\ref{solu}). It is much more simple and convenient than one given in \cite{Tur}. Moreover we present this operator together with the proof that it  do commutes with the TTW Hamiltonian, which is not the case for the operator, presented in \cite{Tur}.

Notice that our presentation is in conflict with the results given in \cite{Tur}. The consistency of our presentation  (\ref{QQQ}) and (\ref{solu}) can be easy verified since functions (\ref{solu}) do solve the determining equations (\ref{de3}) and (\ref{de8}). In addition operator  (\ref{QQQ}) is compatible with transformations (\ref{DT}), (\ref{DT1}) which only change its sign. Unfortunately it is not the case for the $k=3$ integral of motion presented in \cite{Tur} which is not compatible with these transformations.

\section{Eight order integral of motion for the $k=4$ TTW system}

Consider now the TTW system with $k=4$. The  related  potential looks as follows:
\begin{gather}\la{q80}V=V_0+U, \ \ U=V_1+V_2
\end{gather}
where
\begin{gather}\la{q811}V_0=\omega r^2, \ V_1=\frac{\mu r^3}{(2x_1 x_2(x_1^2-x_2^2))^2}, \
V_2=\frac{\nu r^3}{(x_1^4
+x_2^4-6x_1^2x_2^2)^2}\end{gather}
and we denote $\mu=16\alpha$ and $\nu=16\beta$.

The version of the related eight  order integral of motion  presented in \cite{Tur} is drastically cumbersome, it requested seven completed journal page and practically is not verifiable. However, its nice property  is the invariance with respect to transformations (\ref{DT}). We will present much more gentle version of this integral together with its direct deduction.

The eighth order  TTW integral of motion has the following form (refer to Appendix B in \cite{Tur}):
\begin{gather}\la{q8a}Y_8=P_1^8+P_2^8+38P_1^4P_2^4-12P_1^6P_2^2-12P_1^2P_2^6+...\end{gather}
were the dots denote the terms whose order in momenta is lower than eight.

Like in the previous section we start with the maximally possible reduction of the leading terms in (\ref{q8a}). It can be achieved by passing to the following form
\begin{gather}\la{q881}Y_8\to Q^{(4)} =\frac14(Y_8-H^4)=8P_1^4P_2^4-4P_1^4P_2^2-4P_2^4P_1^2+...\end{gather}
where $H$ is the TTW Hamiltonian including potential (\ref{q80}).

It is convenient to represent the related integral of motion in terms of the postulated integrals of motion, i.e.,
\begin{gather}\la{q82}\begin{split}&
Q_{(4)} =\hat H^4-(\hat H\cdot H\cdot \hat H\cdot H) +(F^{10}\cdot \hat L\cdot \hat H\cdot \hat H)+(F^{11}\cdot \hat L\cdot H\cdot H)\\&+(F^{12}\cdot \hat L\cdot H\cdot \hat H)+(F^{13} \cdot H\cdot H\cdot H)+(F^{14}\cdot \hat H\cdot\hat H\cdot \hat H)+(F^{15}\cdot H\cdot \hat H\cdot H)\\&+(F^{16}\cdot\hat H\cdot H\cdot \hat H)+\tilde Q\end{split}\end{gather}
where $ (A\cdot B\cdot C\cdot D)$ denotes the sum of all possible permutations of operators $A, B, C, D$ divided by $4!$, $H$ is the Hamiltonian, $\tilde Q$ has the form represented in (\ref{QaQ}),
\begin{gather}\la{hat}\hat H=P_1^2-P_2^2+\cos(2\varphi)V_0,\end{gather}
$\hat L$ is the second order integral of motion    (\ref{qq01}) which is reduced to the following form:
\begin{gather}\la{Q(2)} \hat L=\hat L_4=L_3^2+r^2(V_1+V_2),\end{gather}
 $V_0, V_1$ and $V_2$ are potentials (\ref{q811}). Such presentation includes  the  leading terms (\ref{q881}) and makes it possible to simplify the following calculations. Indeed, using the identities
\begin{gather} [H, F^k]=A^k, \ C=[H,\hat H] \equiv \ri (\{P_1,( V_1^{(1)}+V_1^{(2)})\}-\{P_2,( V_2^{(1)}\}+V_2^{(2)})\})\end{gather}
where $A^k$ are functions defined in (\ref{00}),
we easy calculate the commutator of operator (\ref{QQQ}) with the Hamiltonian:
\begin{gather}\la{KO}\begin{split}&[H,Q]=4(C\cdot\hat H\cdot\hat H\cdot\hat H)-2(C\cdot\hat H\cdot H\cdot H) +(A^{10}\cdot \hat L\cdot \hat H\cdot \hat H)+(A^3\cdot H\cdot\hat H)\\&+(A^{11}\cdot \hat L\cdot H\cdot H)+(A^{12}\cdot \hat L\cdot H\cdot \hat H)+(A^{15}\cdot H\cdot \hat H\cdot H)+( A^{13}\cdot H\cdot H\cdot H)\\&+(A^{16}\cdot\hat H\cdot H\cdot \hat H)+(A^{14}\cdot\hat H\cdot\hat H\cdot\hat H))+(A^1\cdot H\cdot H)+(A^2\cdot \hat H\cdot \hat H)\\&+(A^4\cdot \hat L\cdot H)+(A^5\cdot \hat L\cdot\hat H)+\{A^6,\hat L\}+\{A^7,H\}+\{A^8,\hat H\}+\{F^8,C\}+\\&2(F^{10}\cdot \hat L\cdot C\cdot\hat H)+(F^{12}\cdot \hat L\cdot H\cdot C)+3(F^{14}\cdot C\cdot\hat H\cdot\hat H)+(F^{15}\cdot H\cdot C\cdot H)\\&+2(F^{16}\cdot C\cdot H\cdot \hat H)+(F^2\cdot C\cdot \tilde H)+(F^3\cdot H\cdot C)+(F^5\cdot \hat L\cdot C)+A^{9}.\end{split}\end{gather}
Equating to zero  commutator  (\ref{KO})  we obtain the system of determining equations for functions $F^k$ whose solutions have the following form (see Appendix  B for some calculation details):
\begin{gather}\la{q83a}\begin{split} &F^{16}=8\sin(2\varphi)^2V_1,  \ F^{15}=4\cos(2\varphi)(\sin(2\varphi)^2V_1+2V_2), \\&   F^{14}=2\cos(2\varphi)(4V_2-2V_1), \ F^{13}=-4\sin(2\varphi)^2V_1,\   F^{12}=\frac{2}{r^2}(2\sin(2\varphi)^2V_1+V_0 ), \\& F^{11}=-\frac{8}{r^2}V_2\cos(2\varphi), \ \ F^{10}=\frac{4}{r^2}(W(\cos(4\varphi)-1)-6V_1+4V_0),\\
&F^{1}=
(5U^2+3WU+2V_0V_1)\cos(4\varphi)-2U^2+5WU+2V_0V_1\\&-\frac12(U^2\cos(4\varphi)^3+
(-9U^2+16V_0V_2)\cos(4\varphi)^2),\\&
F^{2}=4\cos(2\varphi)(2U^2\cos(2\varphi)^4+(U^2+2V_0V_1-WU)\cos(2\varphi)^2-2U(2U-W+V_0)),\\&
F^3 = \cos(4\varphi)^2U^2+(-7U^2+(2W-3V_0)U+V_0W)\cos(4\varphi)\\&-6U^2+(4W+V_0)U+V_0W,\\&
F^4 = \frac{2}{r^2}U(2U\cos(4\varphi)^2-3\cos(4\varphi)U-\cos(4\varphi)W-U+3W),\\&
F^5 = \frac{4}{r^2}\cos(2\varphi)(4U^2\cos(2\varphi)^4+4\cos(2\varphi)^2(-U^2+V_0W)-3U^2+3UW-2V_0W),\\&
F^6 =\frac1{r^2}(
\cos(4\varphi)(4(W-U)V_0-7U^2-UW)-5U^2+7UW+4 V_0(W-U)\\&+17V_0^2V_1
-2V_0U^2\cos(4\varphi)^3-(6U^3+2U^2V_0+17V_0^2V_1-132V_0^2V_2)\cos(4\varphi)^2),\\&
F^7 = -(U^2\cos(4\varphi)^3+(-7U(U-V_0)+V_0W)\cos(4\varphi)^2
\\&+(4U^2+(3W+6V_0)U+2V_0W)\cos(4\varphi)+4U^2+(5(V_0-W))U-7V_0W)U,\\
&
F^8 = 2U\cos(2\varphi)(4U^2+\cos(2\varphi)^2(-11U^2+UW-10UV_0+6WV_0)\\&+2U(U+W)+4V_0(2U-W),\\&
F^9 =\frac1{2^9}V_0^2U((6487U-16850W)\cos(8\varphi)^2+
(16430U+6820W)\cos(8\varphi)\\&-31529U+17198W)+ \frac18U^4(\cos(8\varphi)-1)-(4(2U-W))V_0(U^2+V_0^2).
\end{split}
\end{gather}

Thus we find the eight order integral of motion for $k=4$ TTW system in the form presented in formulae (\ref{KO}) and (\ref{q83a}). This form is rather cumbersome, but in any case it is much more simple than the seven page formula proposed in \cite{Tur}. One more advantage of our approach is that the presented results can be easy verified.

Notice that the analogue of  function $F^9$ given in \cite{Tur} needs two competed  journal pages instead of the two lines presented in  (\ref{q83a}). The analogous situation is with the remaining functions included into the integrals presentation. The reason of such large difference in size is that we use the optimal presentation of the integrals of motion than used in \cite{Tur} where these integrals are presented in the form of anticommutators of the momenta powers with functions of the plane variables. That is why we will not discuss the correctness of the form of the eight order integral of motion presented in \cite{Tur} and restrict ourselves to the presentation of its much more simple and easy verified form.

\section{Discussion}

We make our best to verify the results of the perfect paper \cite{Tur} and represent them in the much more simple and verifiable form. In addition we present the direct proof of the correctness of our representation and hope that it does not include the misprints present in \cite{Tur}.

To achieve this goal we use the special expansions of the higher order integrals of motion in powers of the Hamiltonian and the second  order integrals motion multiplied by function coefficients. Such way in the search for integrals of motion is the direct  generalization  of the novel approach  proposed in \cite{Qu} for the Hamiltonians with  matrix potentials.

We believe that the community of researchers polarised to mathematical physics deserves to
the clear and nice representation of the important results obtained in \cite{Tur}.

\appendix{\large \bf Appendix A}

Here we present the determining equations for the coefficients of the six order integral of motion.

Expression (\ref{COM}) includes  the linear combination of the powers of momenta  $P_aP_bP_cP_dP_e$,   $P_aP_bP_cP_d$, $P_aP_bP_c$, $P_aP_b$ and $P_a$ whose coefficients are unknown functions. Equating  these coefficients to zero we come to the following determining equations for functions $F^k$:
\begin{gather}\la{de3}\begin{split}&\mu^{(4,0)}_1=3V_1, \  \mu^{(0,4)}_2=-3V_2,\\&
\mu^{(0,4)}_1+\mu^{(1,3)}_2=15V_1,\ \mu^{(4,0)}_2+\mu^{(3,1)}_1=-15V_2,\\&
\mu^{(1,3)}_1+\mu^{(2,2)}_2=30V_2,\
\mu^{(3,1)}_2+\mu^{(2,2)}_1=-30V_1,
\end{split}\end{gather}
and equations  (\ref{de7}), (\ref{de8}),
where
\begin{gather}\la{de31}\begin{split}&\mu^{(4,0)} =F_+x_2^2+F^1+F^2+F^3-6V+9\tilde V,\\&
\mu^{(0,4)} =F_-x_1^2+F^1+F^2-F^3+6V+9\tilde V,\\&
\mu^{(3,1)} = -2x_1x_2F_+, \
\mu^{(1,3)} = -2x_1x_2F_-,\ \mu^{(1,1)} = -2x_1x_2F,\\&
\mu^{(2,2)} = r^2F^4+(x_1^2-x_2^2)F^5+2(F^1-F^2)-30\tilde V,\\&
\mu^{(2,0)} = (2F^2+F^3-6V)\tilde V-3V^2+(2F^1+F^3)V
+F_+Ur^2+x_2^2F\\&+F^7+F^8+12\tilde V^2,
\\&
\mu^{(0,2)}  =(F^3-2F^2-6V)\tilde V+3V^2+(2F^1-F^3)V+F_-Ur^2+x_1^2F\\&+F^7-F^8 -12\tilde V^2,
\\&
\mu^{(0,0)} = 4\tilde V^3+F^2\tilde V^2+(F^3V-3V^2+F^8)\tilde V
+F^1V^2+F^7V+FUr^2+F^9.
\end{split}\end{gather}
where $F=F^6+F_5\tilde V+F^4V, F_\pm=F^4\pm F^5$. Notice that $\mu^{(m,n)}$ are nothing but the coefficients for the products $P_1^nP_2^n$ appearing in  (\ref{QQQ}).

In addition, if $\omega=0$ functions $F^k$ should satisfy the following conditions:
\begin{gather}\la{de4}\begin{split}&x_1F^k_1+x_2F^k_2+2F^k=0, k=1, 2, 3
\\&
x_1F^k_1+x_2F^k_2+4F^k, k=4, 5, 6, 7, 8\\&
x_1F^9_1+x_2F^9_2+6F^9=0\end{split}\end{gather}
which are generated by the Hamiltonian  property with respect to the dilatation transformations.

The overdetermined system  (\ref{de3}), (\ref{de4}) were $V$ is potential (\ref{pot1}) is relatively easy integrable. The optimal strategy in construction of its solution is first integrate equations (\ref{de3}), (\ref{de4}) defined for the trivial parameter $\omega$ and then solve once more the subsystem  (\ref{de3}) for $\omega$ trivial using the particular solutions found in the previous step. As a result we obtain  solutions (\ref{solu}).

Notice that these solutions are not defined in the unique fashion  since the related integral of motion can include arbitrary cubic forms of $\hat L_{(3)}$ and $H$
\appendix{\large \bf Appendix B}

Here we present the calculation details  for the eight order integral of motion.

 Equating to zero  commutator  (\ref{KO})  we come to the following system of the determining equations:
\begin{gather}\begin{split}\la{q83}&2V_1-\mu^{(6,0)}_1=0,\ 2V_2-\mu^{(0,6)}_2=0,\\&
8V_1-\mu^{(2,4)}_1-\mu^{(3,3)}_2=0,\\& 8V_2-\mu^{(4,2)}_2-\mu^{(3,3)}_1=0,\\&\mu^{(5,1)}_1+\mu^{(6,0)}_2=0,\\&
\mu^{(4,2)}_1+\mu^{(5,1)}_2=0,\\& \mu^{(0,6)}_1+\mu^{(1,5)}_2=0,\end{split}\\
\begin{split}\la{q84}&6\mu^{(6,0) }V_1+\mu^{( 5,1)}V_2-2\mu^{(4,0)}_1=0,\\&
5\mu^{(5,1)}V_1+2\mu^{(4,2)}V_2-2\mu^{(4,0) }_2-2\mu^{(3,1) }_1=0,\\&
4\mu^{(4,2) }V_1+3\mu^{(3,3) }V_2-2\mu^{(3,1) }_2-2\mu^{(2,2) }_1=0,\\&
3\mu^{( 3,3)}V_1+4\mu^{(2,4) }V_2-2\mu^{(1,3) }_1-2\mu^{(2,2) }V_2=0,\\&
5\mu^{(1,5) }V_2+2\mu^{(2,4) }V_1-2\mu^{(0,4) }_1-2\mu^{(2,2) }_2=0,\\&
6\mu^{(0,6) }V_2+\mu^{(1,5) }V_1-2\mu^{(0,4) }_2=0
\end{split}\end{gather}
where
\begin{gather*}\mu^{(6,0)}=(4 \omega+F_+) x_2^2+2 U+G_+,
\mu^{(0,6)}=(4 \omega+F_-) x_1^2+2 U+G_-\\
\mu^{(4,2)}=(12 \omega+F_+) x_1^2+(-16 \omega-2 F^{10}+2 F^{12}) x_2^2-2 U+F^{15}-F^{16}+3 F^{13}-3 F^{14},\\
\mu^{(2,4)}=(12 \omega+F_-) x_2^2+(-16 \omega-2 F^{10}+2 F^{12}) x_1^2-2 U-F^{15}-F^{16}+3 F^{13}+3 F^{14},\\
\mu^{(5,1)}=-2 x_1 x_2 F_+, \
\mu^{(1,5)}=-2 x_1 x_2 F_-, \
\mu^{(3.3)} = x_1x_2(F^{10}-F^{12}),
\\\mu^{(4,0)}=((2F^{10}+F^{11})U_0+(F^{11}+2F^{12})V++U+F^{4}+F^{5})x_2^2+5U_0^2\\
+(3F^{14}+F^{15}+2F^{16}-4V)U_0-V^2+(3F^{13}+2F^{15}+F^{16})V+r^2F_++U+\tilde F_+,\\
\mu^{(0,4)}=((-2F^{10}+F^{11})U_0+(-F^{11}+2F^{12})V+(F^{10}-F^{11}
+F^{12})U+F^4-F^5)x_1^2+5U_0^2+\\(3F^{14}+F^{15}-2F^{16}+4V)U_0-V^2+(3F^{13}-2F^{15}
+F^{16})V+x_2^2F_-U+\tilde F_-,\\
\mu^{(3,1)} = -4x_1x_2(((F_+)x_1^2-2x_2^2(F^{10}-F^{12}))\omega+UF^{11}+2UF^{12}+F^4+F^5),\\
\mu^{(1,3)} = 4x_1x_2(((F_-)x_2^2+2x_1^2(F^{10}-F^{12}))\omega+UF^{11}-2UF^{12}-F^4+F^5),\\
\mu^{(2,2)} = 2\omega(F_++6\omega)x_1^4+2\omega(F_-+6\omega)x_2^4-4x_1^2x_2^2\omega(F^{10}-F^{12}+8\omega),\\
+((6F^{13}-4U-6F^{14}+2F^{15}-2F^{16})\omega+(F^{11}-2F^{10}+4F^{12})U
+F^4+F^5)x_1^2\\+((-4U-2F^{15}
-2F^{16}+6F^{13}+6F^{14})\omega+(-2F^{10}-F^{11}+4F^{12})U+F^4-F^5)x_2^2\\-2U^2+(6F^{13}
-2F^{16})U+2F^1-2F^3
\end{gather*}
where
$F_\pm=F^{10}+F^{12}\pm F^{11}, G_\pm=F^{16}+F^{13}\pm(F^{14}+F^{15}), \tilde F_\pm=F^1+F^3\pm F^2, U_0=\omega (x_1^2-x_2^2).$

This rather extended system has to be added by equations (\ref{de7}), (\ref{de8}) where
\begin{gather*}\mu^{(2,0)} = 4U_0^3+(F^{10}x_2^2+3F^{14}+F^{16}-2V)U_0^2+(-2V^2+(F^{11}x_2^2+2F^{15}\\+2F^{16}V
+((2F^{10}+F^{11})U+F^{5})x_2^2+(2(F^{10}+(1/2)F^{11}))x_1^2U+F^{2}+2F^{3})U_0\\
+(F^{12}x_2^2+3F^{13}+F^{15})V^2+(((F^{11}+2F^{12})U+F^{4})x_2^2+x_1^2(F^{11}+2F^{12})U\\
+2F^{1}+F^{2})V+((F^{4}+F^{5})U+F^{6})x_2^2+x_1^2(F^{4}+F^{5})U+F^{8}+F^{7},\\
\mu^{(1,1)} = -2x_2((F_+x_1^4+2x_2^2(F^{12}-F^{10})x_1^2+x_2^4F_-
\omega^2+(((F^{11}+2F^{12})U\\+F^4+F^5)x_1^2
+(((2F^{12}U-F^{11})U+F^4-F^5))x_2^2)\omega+U^2F^{12}+UF^{4}+F^{6})x_1,\\
\mu^{(0,2)} = -4U_0^3+(F^{10}x_1^2-3F^{14}+F^{16}-2V)U_0^2+(2V^2+(F^{11}x_1^2+2F^{15}-2F^{16})V\\
+((-2F^{10}+F^{11})U+F^{5})x_1^2-2x_2^2(F^{10}-(1/2)F^{11})U+F^{2}-2F^{3})U_0+\\
(F^{12}x_1^2+3F^{13}-F^{15})V^2+(((-F^{11}+2F^{12})U+F^{4})x_1^2-x_2^2(F^{11}-2F^{12})U
\\+2F^{1}-F^{2})V
+((F^{4}-F^{5})U+F^{6})x_1^2+x_2^2(F^{4}-F^{5})U-F^{8}+F^{7},\\
\mu^{(0,0)}=U_0^4+F^{14}U_0^3+(F^{16}V-V^2+F^{10}(x_1^2+x_2^2)U+F^3)U_0^2\\
+(F^{15}V^2+(F^{11}(x_1^2+x_2^2)U+F^{2})V+F^{5}(x_1^2+x_2^2)U+
F^8)U_0+F^{6}U(x_1^2+x_2^2)+F^{9}\\
+F^{13}V^3+(F^{12}(x_1^2+x_2^2)U+F^{1})V^2
(F^{4}(x_1^2+x_2^2)U+F^{7})V
\end{gather*}
and, for the case $\omega=0$, by the following uniformity conditions
\begin{gather}\la{q85}x_1F^k_1+x_2F^k_2+2F^k_1=0, \ k=13, 14, 15, 16  \\\la{q87}\begin{split}&
x_1F^k_1+x_2F^k_2+4F^k_1=0, \  k=1, 2, 3, 10, 11, 12 \\&
x_1F^k_1+x_2F^k_2+6F^k_1=0,   \  k= 4, 5, 6, 7, 8,
\\&x_1F^9_1+x_2F^9_2+8F^9=0.\end{split}\end{gather}
The system (\ref{q83})-(\ref{q87}), (\ref{de7}), (\ref{de8}) is strongly overdetermined and can be easy solved step by step: first the subsystem (\ref{q83}), (\ref{q85}) and then the remaining equations. As a result we come to the  solutions presented in (\ref{q83a}).

\end{document}